\documentclass[sigconf]{acmart}
 
\AtBeginDocument{%
  \providecommand\BibTeX{{%
    \normalfont B\kern-0.5em{\scshape i\kern-0.25em b}\kern-0.8em\TeX}}}

\copyrightyear{2027}
\acmYear{2027}
\setcopyright{cc}
\setcctype{by}
\acmConference[CHI '27]{Proceedings of the 2027 CHI Conference on Human Factors in Computing Systems}{May 10--14, 2027}{Pittsburgh, PA, USA}
\acmBooktitle{Proceedings of the 2027 CHI Conference on Human Factors in Computing Systems (CHI '27), May 10--14, 2027, Pittsburgh, PA, USA}
\acmDOI{10.1145/3856830.3875721}
\acmISBN{979-8-4007-3071-9/2027/05}

\usepackage{subcaption} 
\usepackage{url}
\usepackage{verbatim}
\usepackage{stfloats}
\makeatletter
\g@addto@macro{\UrlBreaks}{\UrlOrds}
\makeatother
\usepackage{multirow} %tabular cells spanning multiple rows
\usepackage{color} %colour management
\usepackage{enumitem} %better  enumerate, itemize and description

\usepackage{xspace}
\usepackage[most]{tcolorbox}

\newtcbox{\highlight}[1][magenta]{on line, arc=0pt,colback=#1!10!white,colframe=#1!50!black, before upper={\rule[-3pt]{0pt}{10pt}},boxrule=1pt, boxsep=0pt,left=6pt,right=5pt,top=4pt,bottom=3pt}

\newcommand{\notextrefrq}[1]{\hyperref[rq:#1]{\highlight{\textbf{\texttt{\textcolor{gray}{#1}}}}}}

\begin{document}

\title[An Empirical Field-Study on Effects of Interventions Mitigating Phubbing Behavior]{Close Encounters: An Empirical Field-Study on Effects of Interventions Mitigating Phubbing Behavior}

\author{Luca-Maxim Meinhardt}
\email{luca-maxim.meinhardt@live.com}
\orcid{0000-0002-9524-4926}
\affiliation{%
  \institution{Institute of Media Informatics, Ulm University}
  \city{Ulm}
  \country{Germany}
}

\author{Manuela Dragic}
\email{manuela.dragic@uni-ulm.de}
\orcid{0009-0003-8930-8502}
\affiliation{%
  \institution{Institute of Media Informatics, Ulm University}
  \city{Ulm}
  \country{Germany}
}

\author{Ronja Lehle}
\email{ronja-lehle@t-online.de}
\orcid{0009-0002-1222-4215}
\affiliation{%
  \institution{Institute of Media Informatics, Ulm University}
  \city{Ulm}
  \country{Germany}
}

\author{Sophia Ppali}
\email{s.ppali@tudelft.nl}
\orcid{0000-0001-5630-1679}
\affiliation{%
  \institution{TU Delft}
  \city{Delft}
  \country{Netherlands}
}

\author{Enrico Rukzio}
\email{enrico.rukzio@uni-ulm.de}
\orcid{0000-0002-4213-2226}
\affiliation{%
  \institution{Institute of Media Informatics, Ulm University}
  \city{Ulm}
  \country{Germany}
}

\renewcommand{\shortauthors}{Meinhardt et al.}

\begin{abstract}
Phubbing, smartphone use during social encounters, is widespread and associated with reduced attention to the partner. Prior work on phubbing interventions has rarely measured effects during actual phone use in the field. We address this with a two-week within-subject field study (N=20) using an application that detects encounters via Bluetooth beacons. In the intervention condition, a pop-up appeared whenever participants used their phones during an encounter. Bayesian models showed that the intervention did not change whether participants picked up their phone, but once they did, they spent less of the encounter on it. Participants also reported lower distraction and higher conversation intimacy, and tended to feel closer to their partner. The intervention thus did not reduce phubbing occurrence but improved the encounter experience. Whether it succeeded, therefore, depends on what is measured, so we argue that such interventions should be judged by both phone use and encounter quality.
\end{abstract}




\begin{teaserfigure}
\centering
\includegraphics[width=\textwidth]{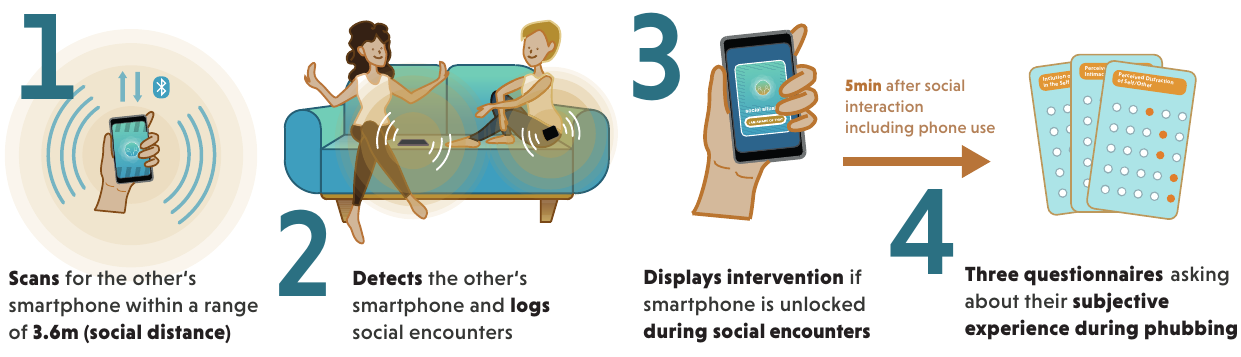}
  \caption{Overview of the study setup. (1) Our Android app continuously scans for the nearby study partner using Bluetooth beacons. (2) When the two participants are within social distance (3.6\,m), the app registers a social encounter. (3) If a participant unlocks their smartphone during a social encounter, the app displays an awareness intervention. (4) Five minutes after each social encounter that included phubbing, participants complete a short questionnaire about their subjective experience.}
  \Description{Four-step illustration of the study procedure, from Bluetooth scanning to the post-encounter questionnaires. Step 1 shows a smartphone emitting Bluetooth signal arcs. Step 2 shows two people sitting on a sofa, each holding a phone, with signal arcs passing between the devices. Step 3 shows a hand holding a phone with the intervention card on screen. An arrow labeled with the five-minute delay leads to step 4, which shows three questionnaire sheets labeled Perceived Distraction of Self and Other, Perceived Conversation Intimacy, and Inclusion of Other in the Self.}
  \label{fig:teaser}
\end{teaserfigure}
\maketitle

\section{Introduction}\label{sec:intro}

Smartphones have become ubiquitous in our everyday lives. People use them while commuting, during meals~\cite{weber_always_2020}, in waiting rooms, and even in bed before falling asleep~\cite{Geng.2021}. While the constant availability enables flexible access to information and communication~\cite{white_information_2010}, much of it is unintentional, and people report getting caught in distraction loops~\cite{HEITMAYER2021106637}. Excessive smartphone usage has been linked to procrastination~\cite{SchnauberStockmann.2018}, distraction from work and study~\cite{Duke.2017}, disrupted sleep~\cite{Lanaj.2014}, and negative emotional states such as exhaustion and anxiety~\cite{lepp2014relationship}. Such concerns have motivated a growing body of digital wellbeing research that helps people regulate their own device use~\cite{mongeroffarello2019race, alberto_2023}. 

Much of smartphone use also happens in the presence of others~\cite{vanden_abeele_phubbing_2019}. When someone checks their smartphone during a social encounter, their attention shifts away from the people around them~\cite{vanden_abeele_phubbing_2019}. This behavior is commonly referred to as phubbing~\cite{chotpitayasunondh_how_2016}, a blend of \textit{phone} and \textit{snubbing}, which describes ignoring others in favor of one's smartphone. Research shows that during a one-hour social encounter, the probability of phubbing at least once is about 90\%~\cite{reiter_investigating_2024}.
Despite its prevalence, phubbing is generally perceived as inappropriate and impolite~\cite{Miller-Ott.2017, FORGAYS2014314, avgustis_respecifying_2023, alsaggaf_phubbing_2019}. Further, it also has negative social consequences such as reduced perceived communication quality and feelings of belongingness~\cite{chotpitayasunondh_effects_2018}, and lower perceived conversation intimacy~\cite{vanden_abeele_phubbing_2019}. In romantic relationships, phubbing has been found to increase conflicts about phone use, which in turn lowers relationship satisfaction and may even contribute to depressive symptoms~\cite{roberts_my_2016}. Similar patterns appear in family contexts, where parental phone use is linked to reduced responsiveness toward children~\cite{hiniker_texting_2015} and recurring tensions with teenagers~\cite{davis_everythings_2019}.

Although the effects of phubbing are well known, it remains difficult to address because it often occurs habitually and without intent~\cite{chotpitayasunondh_how_2016, avgustis_respecifying_2023, martinsson_coworker_2025}. The gap between negative attitudes and actual behavior makes phubbing a particularly challenging target for behavior-change interventions. Prior work has proposed various approaches to reduce smartphone usage in general, such as usage timers~\cite{hiniker2016mytime}, notifications that encourage mindful engagement~\cite{Purohit2021,2023cocreation, Terzimehic.2022b}, and interface changes that remove attention-capturing features like infinite scrolling~\cite{Purohit.2023, orzikulova_finerme_2023, lee_purpose_2025}. While these interventions have been shown to effectively reduce overall usage, their implications for phubbing remain unclear, as they were rarely evaluated during social encounters.

Only a few systems explicitly target phubbing, and these have not been widely adopted in practice~\cite{reiter_investigating_2024}. Existing approaches typically rely on restrictive mechanisms such as group-based device locking~\cite{ko_lock_2015, ko_lock_2016} or ambient feedback systems~\cite{choi_lockdoll_2016, jensen_provotyping_2023}. Prior work has suggested that these interventions can reduce perceived smartphone distraction and usage during group activities~\cite{ko_lock_2016}, but restrictive interventions have also been criticized for undermining users' sense of autonomy~\cite{Okeke.2018, lukoff2022designing}. Restriction also treats all phone use as a problem, although not all of it draws people away from the social encounter. Phones are used to share photos or look up information for the group~\cite{weber_always_2020}, and using technology together can enrich a social encounter rather than disrupt it~\cite{sakel_understanding_2025}. As an alternative, awareness-based interventions aim to make users conscious of their phone use during social gatherings~\cite{genc_designing_2020}. Because they leave the device accessible, the user decides whether a given use serves the social encounter. However, two gaps remain, as researchers rarely measure the effect of these interventions on phubbing behavior directly. Most empirical evaluations rely on interviews or self-report rather than logged phone use~\cite{jensen_provotyping_2023, khatra_agent-based_2024, choi_lockdoll_2016}. Further, the social encounters they target are detected manually~\cite{ko_lock_2016, choi_lockdoll_2016} or by coarsely defined GPS radii~\cite{khatra_agent-based_2024}. As a result, it remains unclear how such interventions perform during real-world social encounters, and researchers have advocated for in-the-field assessment of phubbing as the necessary next step for such interventions~\cite{reiter_investigating_2024}. Therefore, this work is driven by the following research question:

\smallskip
\begin{quote}
      \textbf{What effects does an awareness-based intervention have on phubbing behavior and the subjective experience of social encounters?}
\end{quote}
\smallskip

\noindent To explore this research question, we conducted a two-week field study with $N=20$ participants recruited in pairs. A custom Android application detected social encounters automatically via Bluetooth Low Energy (BLE) beacons whenever the two partners were within social distance (3.6\,m, following \citet{hall1966hidden}), and classified unlocking the phone during an encounter as phubbing behavior. In the counterbalanced within-subject study, participants spent one week in the control condition, in which the app only logged their behavior, and one week in the intervention condition, in which a pop-up reminded them that they were in a social encounter. This intervention follows the principle of awareness-based \textit{enlighteners}~\cite{genc_designing_2020}, which aim to make users conscious of their social behavior rather than restricting device access. After each encounter involving phubbing behavior, participants completed a short in-situ questionnaire with three measures about their experience.

Using Bayesian multilevel models, we found that, with the intervention, participants felt less distracted, rated their conversations as more intimate, and tended to feel closer to their partner. In contrast, the intervention did not make participants pick up their phone less often across social encounters, but once they did, it reduced their usage time. As the pop-up appeared only after unlocking, it could not prevent the pickup, and its effect did not carry over to later encounters. This suggests that awareness alone, delivered once the phone is already in hand, can shorten phone use but not reduce how often it occurs. However, prior work suggests that preventing the pickup may matter, as turning to the phone itself can be disruptive~\cite{vanden_abeele_phubbing_2019}. Even brief phone use has been found to make phone users appear less attentive and to lower perceived conversation quality~\cite{vanden_abeele_effect_2016}. 
Whether the intervention counts as successful therefore depends on what is measured, as it improved the experience but did not reduce how often participants picked up their phone. We discuss what this means for interventions that leave agency with the user, and for platforms that may present such features as wellbeing measures without reporting their effect on behavior~\cite{beattie_framing_2020, docherty_facebooks_2020}.

\begin{tcolorbox}[enhanced, breakable, colback=orange!0, colframe=orange!6,
  borderline west={2.5pt}{0pt}{orange!80!black}, sharp corners, boxrule=0pt,
  left=8pt, right=0pt, top=0pt, bottom=0pt]
{\textbf{Contribution Statement}: 

\textit{Empirical study that tells us about how people use a system~\cite{Wobbrock.2016}}}

\smallskip
\smallskip

\noindent We contribute a two-week within-subject field study ($N = 20$) evaluating a real-time, awareness-based intervention against phubbing. It builds on an Android application that detects phubbing in the field by combining BLE-based proximity sensing with logged phone use. We show that such an intervention improves how social encounters are experienced and shortens phone use, but does not reduce how often participants pick up their phone. From this, we draw three implications for HCI design. First, because turning to the phone may itself disrupt a social encounter and a post-unlock intervention cannot prevent the pickup, interventions need to act before the pickup. Second, an intervention of this kind can be called successful or unsuccessful depending on whether experience or behavior is measured, so researchers should report both. Third, we speculate about \textit{wellbeing-washing} as a possible risk, since a feature that improves how phone use feels without reducing its occurrence could let a platform appear responsive to criticism while the conditions producing the harm remain in place.
\end{tcolorbox}

\section{Related Work}
The term phubbing, a blend of \textit{phone} and \textit{snubbing}, refers to the act of attending to a smartphone in the company of others and thereby disengaging from the ongoing social encounter~\cite{chotpitayasunondh_how_2016, vanden_abeele_phubbing_2019}. The behavior is widespread, as \citet{vanden_abeele_phubbing_2019} showed that phubbing occurred in 62\% of observed conversations. Given its prevalence, prior research has examined both the effects of phubbing on social encounters and the design of interventions intended to mitigate it.

\subsection{Predictors and Effects of Phubbing on Social Encounters}
% Research on the predictors of phubbing identifies both dispositional factors and immediate situational triggers.
\citet{chotpitayasunondh_how_2016} surveyed 251 smartphone users and showed that phubbing is the outcome of smartphone addiction, which is itself predicted by fear of missing out, internet addiction, and low self-control. \citet{tng_are_2018} further extended these findings, showing that internet addiction is the strongest predictor of phubbing. In contrast, being open-minded reduces smartphone usage during social encounters~\cite{tng_are_2018}. Further, the tendency of social anxiety and social exhaustion also increases the likelihood of phubbing friends~\cite{Sun10092022, martinsson_coworker_2025}. Beyond these dispositional factors, social dynamics also contribute to phubbing behavior. Being exposed to phubbing by others increases the likelihood of engaging in it oneself, which in turn contributes to the perception that phubbing is socially acceptable~\cite{chotpitayasunondh_how_2016}. Similarly, \citet{Miller-Ott.2017} found that people start phubbing in response to being phubbed as a face-saving strategy, which creates a reciprocity loop. Although the negative consequences of phubbing are recognized, individuals explain their own phone use through more favorable motives and consider themselves better at dividing attention than others~\cite{barrick_unexpected_2022}. This might be the reason why smartphone usage is also common during meals with others~\cite{weber_always_2020, moser_technology_2016}. 
% Here, individuals' own usage frequency was the strongest predictor of how appropriate they considered the same behavior in others~\cite{moser_technology_2016}. 
\citet{weber_always_2020} observed that phone use during meals was typically oriented toward supporting the ongoing conversation, e.g., by sharing photographs or looking up information relevant to the group. This pattern aligns with research identifying recurring triggers for smartphone use in social situations, such as incoming notifications, lulls in conversation, and the need to retrieve information for the group~\cite{oduor_frustrations_2016}.

% The consequences of phubbing have been documented across observational, experimental, and self-report designs. 
Moreover, phubbing has been associated with reduced perceived attention from the partner~\cite{choi_lockdoll_2016, davis_everythings_2019, hiniker_texting_2015} and lower interpersonal engagement~\cite{genc_designing_2020}. In a controlled experiment with simulated dyadic conversations, \citet{chotpitayasunondh_effects_2018} showed that increased phubbing lowered perceived communication quality and relationship satisfaction, with effects mediated by threats to belongingness and shifts in affect. In long-term romantic contexts, partner phubbing has been found to be linked indirectly to depressive symptoms via reduced relationship and life satisfaction~\cite{roberts_my_2016}.

\subsection{Interventions to Mitigate Phubbing Behavior}
Given these consequences, HCI research has explored several approaches to reduce phubbing during social encounters. Earlier work in the field explored restriction-based interventions~\cite{ko_lock_2015, ko_lock_2016}. For instance, \textit{Lock n' LoL}~\cite{ko_lock_2015, ko_lock_2016} synchronously restricts smartphone access during a social group encounter and requires group permission to unlock. In a 25-day campus deployment, perceived smartphone distraction decreased after use of the app, an effect the authors attribute to synchronous social awareness that fosters a sense of connectedness and reduces the social vulnerability caused by smartphone distraction~\cite{ko_lock_2016}. An alternative to restriction-based approaches was proposed by \citet{genc_designing_2020}. Through a series of design workshops the authors synthesized this space into four design categories, namely \textit{enlighteners} that create awareness of the current state of encounter, \textit{preservers} that mitigate the triggers of phone checking, \textit{supporters} that raise conversation quality and bridge lulls, and \textit{compliers} that accommodate a user's wish to withdraw. For example, within the \textit{enlightener} category, the cat-shaped artifact \textit{LockDoll}~\cite{choi_lockdoll_2016} communicates a group's collective smartphone use through light and arm gestures. In a pilot study, participants reported becoming more conscious of their own phone use and described the artifact as a way to raise awareness of smartphone use without the direct confrontation that many people are reluctant to initiate~\cite{choi_lockdoll_2016}.

In domestic settings, \citet{jensen_provotyping_2023} deployed \textit{Tempus} an intervention that lowers network quality whenever a family member uses a phone near others, with quality restored only when the family uploads a photograph of a shared activity. Reframing accountability as a collective rather than an individual matter, the system led families to treat network conservation as a joint task and prompted shared non-phone activities such as playing board games. \citet{khatra_agent-based_2024} developed an app-based intervention that communicates smartphone activity, such as app name and duration, to the partner's phone. They compared an agent-based version to a text-based variant in a seven-day study with 12 couples. Both versions raised awareness of phubbing behavior, but the agent-based version also reduced the interpersonal tension associated with raising the phubbing topic, as participants experienced the mediating agent as a neutral third party rather than a partner voicing a complaint. 

Across research, two limitations recur. First, the effect on phubbing behavior is rarely measured directly. Most systems were evaluated qualitatively through interviews and observations~\cite{jensen_provotyping_2023, khatra_agent-based_2024, choi_lockdoll_2016}, so reported reductions rest on participant accounts rather than logged behavior. \textit{Lock n' LoL}~\cite{ko_lock_2015, ko_lock_2016} is an exception in using a quantitative outcome, but it measured perceived smartphone distraction and time spent in its locking mode rather than actual smartphone use. Second, the social encounters these systems target are not detected automatically. \textit{Lock n' LoL} requires users to start a shared session manually~\cite{ko_lock_2016}, \textit{LockDoll} relies on motion sensors with manual pairing~\cite{choi_lockdoll_2016}, and \citet{khatra_agent-based_2024} infers co-location from a 100\,m GPS radius, far wider than social distance~\cite{hall1966hidden}. \citet{reiter_investigating_2024} proposed measuring phubbing by combining smartphone logs with self-reported social encounters. However, their approach still depends on participants to report when encounters occur, and repeated prompts may themselves cause phone use during the encounters being studied. They therefore name passive detection of social encounters as an important next step and list Bluetooth data for detecting nearby people among the required signals. Our work addresses both gaps by detecting social encounters through BLE proximity and evaluating a real-time enlightener intervention on both logged phone use and subjective experience.

\section{User Study}

The goal of our study was to investigate how real-time detection and intervention of phubbing affect users' smartphone behavior and subjective experiences during social encounters. Hence, we conducted a 14-day within-subject field study ($N = 20$). Participants registered in pairs, yielding a total of $n=10$ pairs. Each pair experienced both conditions: one week without an intervention (control) and one week with an intervention. The order of conditions was counterbalanced across pairs.

\subsection{Apparatus}\label{sec:apparatus}
We developed an Android application to detect and intervene in phubbing behavior in real time. The app ran as a foreground service~\cite{android_foreground_services} on participants' smartphones for the duration of the two-week study.
To detect social encounters, the app used BLE beacon technology via the AltBeacon library (version 2.19.3)~\cite{altbeacon_library}. Each smartphone simultaneously transmitted and scanned for beacon identifiers. All participants within the same study pair shared a group-scoped identifier, which allowed the two members of a pair to detect each other. The app scanned in a duty cycle of 1\,s of active scanning followed by a 10\,s pause. Proximity between participants was estimated from the received signal strength, using a reference transmission power of $-59$\,dBm at one meter. To reduce the noise inherent in signal-strength-based ranging, distance estimates were smoothed in two stages, first through the running-average filter provided by the AltBeacon library and then through a four-sample circular buffer that averaged the four most recent distance estimates before the threshold was applied. A social encounter was defined when two participants were within 3.6\,meters of each other, corresponding to the upper bound of Hall's social distance (1.2--3.6\,m), the range at which people typically interact in social settings~\cite{hall1966hidden}. Through testing across several smartphone models, we verified that the app registered an encounter when two phones were within this distance. A 30-second buffer was applied after a participant left this range to account for brief interruptions or detection inaccuracies.
Smartphone usage during a social encounter was detected through an unlock receiver integrated into the background service. If a participant unlocked their phone while in a social encounter, this was logged as phubbing behavior. The specific applications opened during phone use were captured separately through Android's accessibility service~\cite{android_accessibility_service}.

\begin{figure}[h!]
    \centering
    \includegraphics[width=0.3\linewidth]{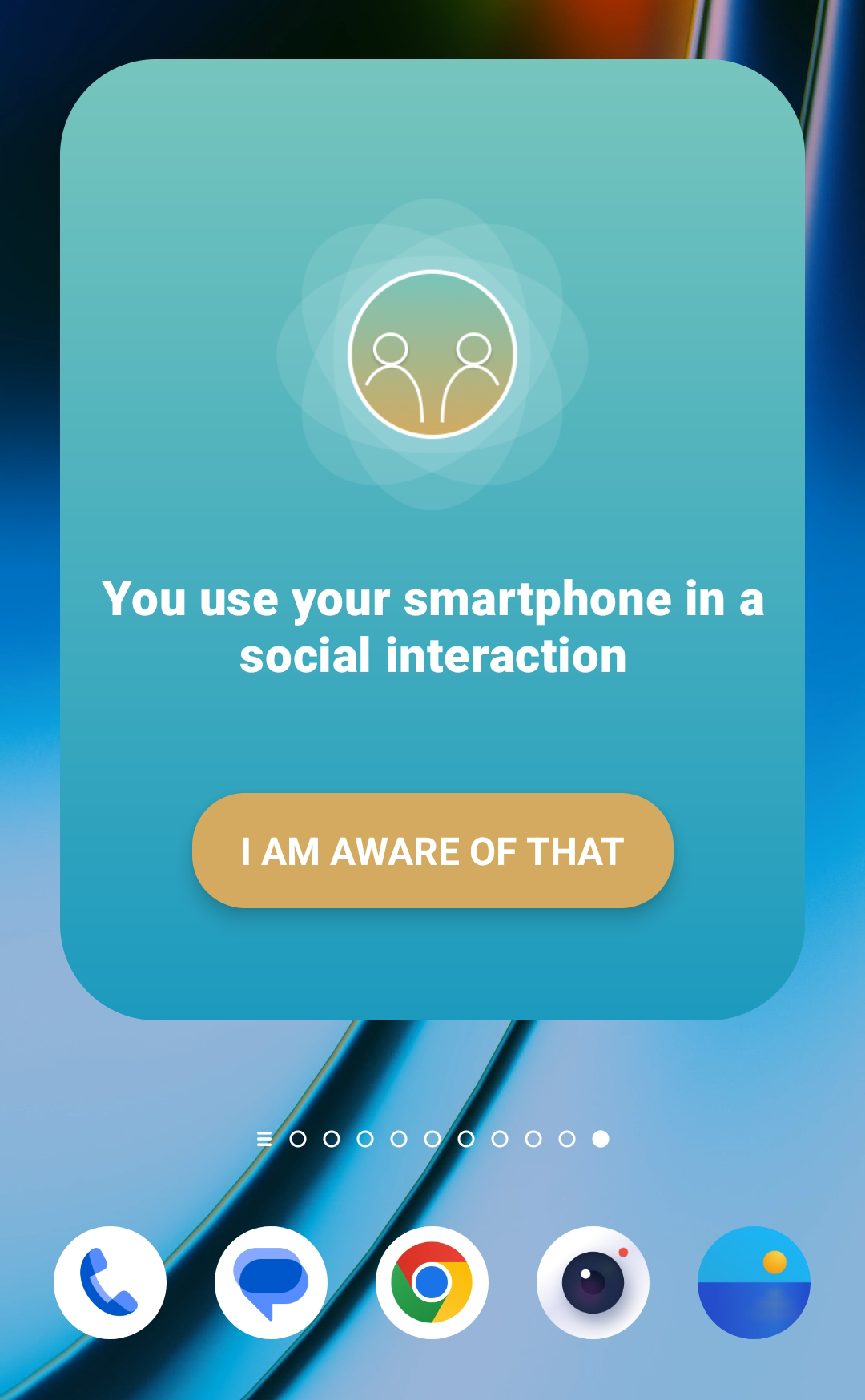}
    \caption{Screenshot of the pop-up intervention. When the app detects a social encounter with the partner, a pop-up notifies the participant that they are using their phone during a social encounter.}
    \Description{Screenshot of an Android home screen with the intervention shown as a rounded card over the middle of the screen. The card contains a circular icon of two figures, the message "You use your smartphone in a social encounter", and a single button labeled "I am aware of that".}
    \label{fig:intervention}
\end{figure}

In the intervention condition, a real-time intervention was displayed immediately when phubbing was detected (see \autoref{fig:intervention}). The intervention appeared as a pop-up overlay shown on top of the active application. The overlay was a visual reminder that states \textit{You use your smartphone in a social encounter}. To close the pop-up participants had to click on the button labeled with \textit{I am aware of that}. In the control condition, the app logged all social encounters and smartphone usage without delivering any intervention. Five minutes after a social encounter in which the participant had used their phone, the app prompted them with a notification to complete a short questionnaire about the prior encounter. Alongside the questionnaire responses, the app logged the start and end times of social encounters, the duration of phone use, and the applications used. All data were transmitted in real time to a Firebase Firestore cloud database~\cite{firebase_firestore}.

\subsection{Procedure}\label{sec:procedure}
Each pair attended an onboarding session together. To minimize demand characteristics, the study was introduced under the cover story of evaluating an application to track distances between dyads. Participants installed the application on their personal Android devices, granted the required permissions, provided demographic information, and signed a consent form approved by the university's ethics committee covering the collection and use of their behavioral and self-report data. The application then ran continuously on both devices for 14 days, switching conditions automatically after the first seven days. No contact with the research team was required during this period unless technical problems arose. At the end of the two weeks, participants received 10€ as compensation, were asked to delete the application, and were informed about the actual aim of the study. They were offered the option to have their data removed, which no participant chose.

\subsection{Participants}\label{sec:participants}
Twenty participants (10 female, 10 male; age range: 21--56 years, $M = 31.45$, $SD = 8.99$, $Mdn = 29$) were recruited in 10 pairs for this study. To be eligible, participants had to meet in person at least twice per week and could not share a household, since cohabiting pairs would produce long sessions of co-presence that might not be intentional social encounters. Among the 10 pairs, five were romantic relationships, three were friendships, one consisted of work colleagues, and one was a family relationship. Some pairs, especially romantic partners, may still have stayed at each other's home for a night or a weekend. This is unlikely to bias the comparison, because each condition lasted a full week and condition order was counterbalanced, so such stays occurred under both conditions.

\subsection{Measurements}\label{sec:measurements}
To evaluate the effects of the intervention, we combined passively logged behavioral data with repeated self-report measures collected after each smartphone usage within a social encounter.

\subsubsection{Phubbing Behavior}
The app recorded the duration of each smartphone-use episode during a social encounter. Because social encounters varied in duration (between less than 1~min and over 5~h), raw smartphone-use duration does not provide a fair comparison across encounters. Using a phone for 60 seconds during a 2-minute encounter represents a different level of phubbing behavior than using it for 60 seconds during a 60-minute encounter. We therefore calculated the proportion of each social encounter spent on the smartphone, obtained by dividing the total duration of smartphone use during the encounter by the duration of the encounter.

\subsubsection{Subjective Experience}

Five minutes after each social encounter involving smartphone use, participants received a notification asking them to complete a short in-situ survey. This survey assessed participants' subjective experience.
The first two measures were originally used by \citet{vanden_abeele_phubbing_2019}, who combined items from existing validated scales into new composite instruments to study the effects of mobile phone use during face-to-face conversations. The detailed questionnaire items used in this study are shown in \autoref{app:usedquestionaires}.

\textbf{Perceived Distraction of Self and Others.} 
Participants rated their own distraction and the perceived distraction of their partner using the \textit{Attentional Allocation Scale}~\cite{harms2004internal}. Items were rated on a 7-point Likert scale (1 = \textit{strongly disagree} to 7 = \textit{strongly agree}), with higher scores indicating greater perceived distraction.

\textbf{Perceived Conversation Intimacy.} 
Participants rated how emotionally connected they felt towards their partner during social encounter using a 5-item composite scale that \citet{vanden_abeele_phubbing_2019} assembled from the \textit{Fear of Intimacy Scale}~\cite{descutner1991development}, and the \textit{Miller Social Intimacy Scale}~\cite{miller2000miller}. Items were rated on a 7-point Likert scale (1 = \textit{strongly disagree} to 7 = \textit{strongly agree}), with higher scores reflecting greater intimacy.

Additionally, we measured \textbf{Inclusion of Other in the Self} using the single-item pictorial scale by~\citet{aron1992inclusion}, where participants indicated their perceived closeness to their partner by selecting one of seven pairs of increasingly overlapping circles, ranging from 1 (no overlap) to 7 (near-complete overlap).

\subsubsection{Context of Phubbing}
To capture the situational context of each social encounter where phubbing occurred, we asked participants to describe the purpose of their meeting in a free-text field that occurred below the questionnaires. We also logged the applications used during phubbing.

\subsection{Statistical Analysis}\label{sec:analysis}
We analyzed all outcomes using Bayesian multilevel models (\texttt{brms} package in R~\cite{burkner_brms_2015}). Unlike classical frequentist approaches, Bayesian methods do not depend on large sample sizes to produce reliable estimates, making them well-suited for small-sample designs like ours~\cite{kay_researcher-centered_2016, van_de_schoot_systematic_2017}. They also describe the size and certainty of an effect instead of reducing it to a binary significance decision~\cite{schad_toward_2021}. We fitted one model per outcome, matched to the data type:
\begin{itemize}[leftmargin=1em]
  \item \textbf{Phubbing behavior} We defined our behavioral measure as the percentage of each encounter spent on the smartphone. Since this measure is a proportion in $[0,1]$ with a large amount of exact zeros (84.2\%), we modeled it with a zero-inflated Beta regression~\cite{heiss_guide_2021}, which separates the probability of no phone use (zi) from the share of phone use when the phone was picked up ($\mu$, with precision $\phi$). Because the intervention appeared only after unlocking, it could not affect whether the first pickup of an encounter occurred. The zero-inflated part therefore captures whether the intervention carried over into fewer pickups in later social encounters.
  \item \textbf{PDSO and PCI} are averages across several rating items (6 for PDSO, 5 for PCI; see \autoref{app:usedquestionaires}) each on a 7p-Likert scale, so they approach an interval-like scale rather than a strictly ordinal one. Both measures deviated from normality. We therefore used a Student-$t$ distribution as it is useful for Bayesian models  ``\textit{when data appear to have outliers beyond what would be accommodated by a normal distribution}''~\cite[p.~458]{kruschke_doing_2015}.
  \item \textbf{IOS} is a single 7p-Likert item on an ordinal scale. Hence, we modeled it with a cumulative (logit) model~\cite{burkner_ordinal_2019} and report the effect as the difference in the expected rating.
\end{itemize}

\begin{figure*}[h]
  \centering
  \includegraphics[width=\textwidth]{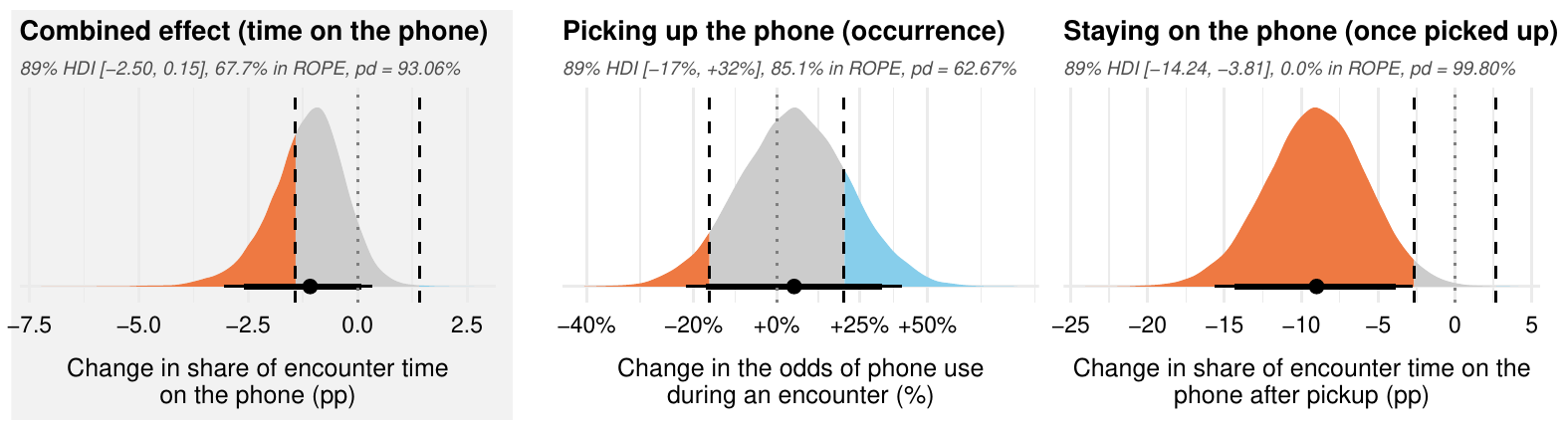}
  \caption{Posterior distributions of the intervention effect on \textit{phubbing behavior} (intervention minus control). Left: combined effect on the share of encounter time spent on the phone. Center: change in the odds of using the phone during an encounter. Right: change in the share of encounter time spent on the phone once it was picked up. Dashed lines mark the ROPE.}
  \label{fig:phubbing_components}
  \Description{Three posterior distribution plots side by side, each with a median point, a horizontal bar for the 89 percent HDI, dashed lines at the ROPE boundaries and a dotted line at zero. Parts of a distribution outside the ROPE are orange for decreases and blue for increases, the part inside is gray. Left, combined effect, highlighted with a light gray background: change in share of encounter time on the phone in percentage points, centered near minus 1, 89 percent HDI minus 2.50 to 0.15, 67.7 percent in ROPE, pd 93.06 percent. Middle, picking up the phone: change in the odds of phone use in percent, centered near plus 5, 89 percent HDI minus 17 to plus 32, mostly inside the ROPE at 85.1 percent, pd 62.70 percent. Right, staying on the phone once picked up: change in percentage points, centered near minus 9, 89 percent HDI minus 14.24 to minus 3.81, entirely outside the ROPE, pd 99.80 percent.}
\end{figure*}

\noindent All models included condition (intervention vs.\ control) as a predictor. Because each dyad experienced both conditions in counterbalanced order, we also included the study week (period) and whether a dyad started with the intervention (order). As both partners' devices logged the same social encounters, we accounted for the pair structure by nesting participants within dyads (\texttt{(1 | dyad/participant)}). For phubbing behavior, the predictors and the nested intercepts were included in both the zero-inflation and the mean part of the model. We did not let the intervention effect vary between pairs (random slopes), because such variation cannot be estimated reliably with only ten dyads~\cite{maas_sufficient_2005}, and simpler models are generally more suitable for small samples~\cite{matuschek_balancing_2017}. Following \citet{lemoine_moving_2019}, we used $\mathcal{N}(0, 1)$ as weakly informative priors on all regression coefficients and fitted each model with 4 chains of 11{,}000 iterations, including 1{,}000 warmup iterations. Full model specifications and parameter estimates are reported in \autoref{app:parameters}.

All models converged ($\hat{R} \leq 1.01$, bulk ESS $> 7{,}000$). A power-scaling sensitivity analysis~\cite{kallioinen_detecting_2024} showed that all condition and period effects were dominated by the data, except for IOS, where prior and data pulled in different directions. Refitting this model with a wider prior yielded a larger effect, so our prior did not inflate it (for details see \autoref{app:prior_checks}). Posterior predictive checks showed that the models reproduced the observed data well, with minor deviations reported in \autoref{app:posterior_checks}.

\begin{figure}[b]
    \centering
    \includegraphics[width=0.99\linewidth]{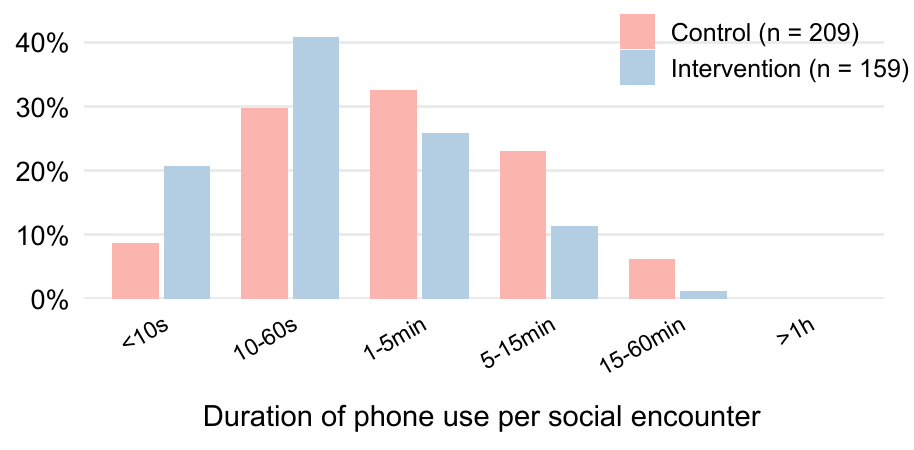}
    \caption{Distribution of the duration of phone usage during a social encounters for the intervention and control condition}
    \label{fig:hist_duration_phubbing}
    \Description{Grouped bar chart comparing how long phone use lasted in each condition. The horizontal axis gives six duration bins, under 10 seconds, 10 to 60 seconds, 1 to 5 minutes, 5 to 15 minutes, 15 to 60 minutes, and over 1 hour. The vertical axis gives the percentage of phone use episodes from 0 to 40 percent. Control episodes number 209 and intervention episodes 159. Intervention episodes concentrate in the two shortest bins, at roughly 21 and 41 percent against roughly 9 and 30 percent for control. Control episodes are more frequent in the longer bins, at roughly 33, 23, and 7 percent for 1 to 5 minutes, 5 to 15 minutes, and 15 to 60 minutes, against roughly 26, 11, and 2 percent for intervention. Both conditions are near zero above one hour.}
\end{figure}

% \newpage

\subsubsection{Reporting}
For each effect, we report the posterior median and the 89\% highest density interval (HDI), which is the range that contains the 89\% most probable values of the effect. Unlike a frequentist confidence interval, the HDI can be read directly as the range in which the effect lies with 89\% probability, given the data and the model. The probability of direction (pd) is the share of the posterior that supports a direction, ranging from 50\% to 100\%. It is closely related to the frequentist $p$-value, since a two-sided $p$ roughly corresponds to $2 \times (1 - \text{pd})$, so that pd = 97.5\% corresponds to $p \approx .05$~\cite{makowski_indices_2019}. Following \citet{makowski_indices_2019}, pd $> 95\%$ is read as a possibly existing effect, $> 97\%$ as likely existing, and $> 99\%$ as probably existing. Yet, whether an effect exists does not tell whether it is large enough to matter in practice. Bayesian analyses therefore define a region of practical equivalence (ROPE), a range of values around zero that is considered too small to be practically relevant~\cite{kruschke_rejecting_2018}. In line with \citet{kruschke_rejecting_2018}, we set the ROPE to $\pm$0.1~SD of each outcome, which corresponds to a negligible standardized effect~\cite{cohen_statistical_1988}. An effect was considered practically relevant when less than 2.5\% of its HDI fell inside the ROPE; otherwise it was considered undecided~\cite{makowski_indices_2019}. To test whether our conclusions depend on the ROPE width, we repeated the analysis for widths between 0.01 and 0.3~SD (\autoref{app:rope_sensitivity}). Reporting adheres to the guidelines of \citet{kruschke_bayesian_2021} and \citet{makowski_indices_2019}.

\subsection{Results}

Over the two-week study, the app recorded 2{,}329 social encounters in total ($M = 116.4$ encounters per participant, $SD = 77.9$). The encounters had an average duration of 7.7~min ($SD = 20.4~min$, $Mdn = 2.4~min$). Of these encounters, 15.8\% involved phubbing behavior, rising to 45.9\% for encounters lasting at least ten minutes. For social encounters that involved phone use, participants used their phones descriptively longer in the control condition ($M = 4.5$ minutes, $SD = 6.27$) than in the intervention condition ($M = 1.95$ minutes, $SD = 3.22$, \autoref{fig:hist_duration_phubbing}). Participants completed 77 questionnaires (37 control, 40 intervention), on average 3.85 per participant ($SD = 5.97$), with 1.85 ($SD = 2.94$) in the control and 2.00 ($SD = 3.43$) in the intervention condition. Further descriptive statistics are provided in \autoref{app:descriptive}.

\subsubsection{Phubbing Behavior}\label{sec:percentage}
We first report the combined effect of the intervention and then separate it into whether participants picked up their phone and how long they stayed on it.

\paragraph{Combined effect}
Taking both parts of the model together, participants tended to spend less of their encounters on the phone with the intervention than without it ($\Delta = -1.08$pp, 89\% HDI [$-2.50$, $0.15$], pd = 93.06\%), see \autoref{fig:phubbing_components} left. The evidence for this reduction is weak, and 67.7\% of the HDI fell inside the ROPE ($\pm$1.42pp), so it remains undecided whether the intervention changed overall phone use in a way that matters in practice. The model yielded a marginal $R^2$ of 0.01 and a conditional $R^2$ of 0.04.

\paragraph{Picking up the phone vs.\ staying on it}
The two parts of the model show why the overall effect is small. We found no evidence that the intervention changed whether participants picked up their phone during an encounter (see \autoref{fig:phubbing_components} center). The odds of phone use changed by $+5\%$ (89\% HDI [$-17\%$, $+32\%$], pd = 62.67\%), but most of the HDI (85.1\%) fell inside the ROPE. As the pop-up appeared only after unlocking, this indicates that its effect did not carry over into fewer pickups in later encounters. Once participants had picked up their phone, however, they spent clearly less of the social encounter on it ($\Delta = -9.01$pp, 89\% HDI [$-14.24$, $-3.81$], pd = 99.80\%, 0\% in ROPE), see \autoref{fig:phubbing_components} right. So the intervention did not reduce how often participants used their phone, but it made them put it away sooner. Independent of the intervention, participants used their phone in fewer encounters in the second week (zi: $0.27$, 89\% HDI [$0.03$, $0.50$], pd = 97\%). Since the order of conditions was counterbalanced and period was included in the model, this decline does not affect the intervention effects reported above.

\subsubsection{Subjective Experience}\label{sec:subjective}
\begin{figure*}[t]
  \centering
  \begin{subfigure}[t]{0.32\textwidth}
    \includegraphics[width=\linewidth]{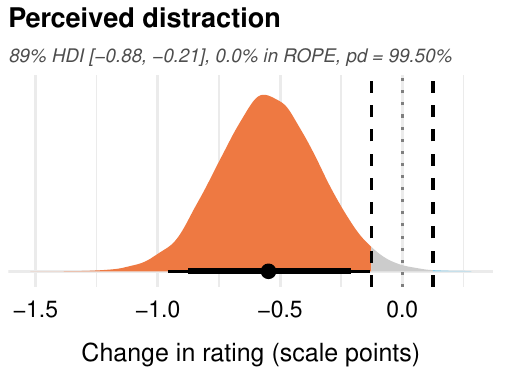}
    \caption{Perceived Distraction~\cite{vanden_abeele_phubbing_2019}}\label{fig:diff_pdso}
  \end{subfigure}\hfill
  \begin{subfigure}[t]{0.32\textwidth}
    \includegraphics[width=\linewidth]{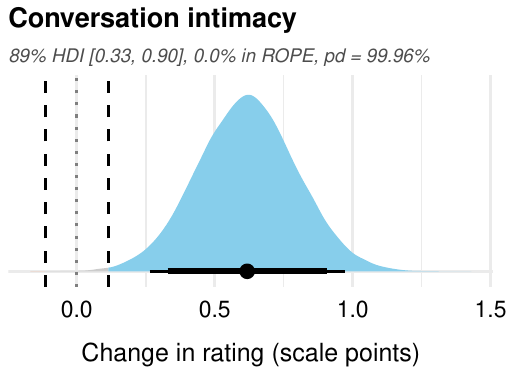}
    \caption{Perceived Conversation Intimacy~\cite{vanden_abeele_phubbing_2019}}\label{fig:diff_pci}
  \end{subfigure}\hfill
  \begin{subfigure}[t]{0.32\textwidth}
    \includegraphics[width=\linewidth]{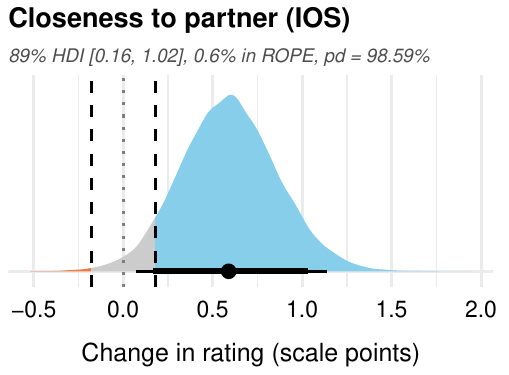}
    \caption{Inclusion of Other in the Self~\cite{aron1992inclusion}}\label{fig:diff_ios}
  \end{subfigure}
  \caption{Posterior distributions of the intervention effect on the \textit{subjective measures}. Dashed lines mark the ROPE.}
  \label{fig:posterior_diffs}
  \Description{Three framed posterior distribution plots side by side, each with a median point, a horizontal bar for the 89 percent HDI, dashed lines at the ROPE boundaries and a dotted line at zero. (a) Perceived distraction, in orange: centered near minus 0.6 scale points, 89 percent HDI minus 0.94 to minus 0.27, entirely outside the ROPE, pd 99.74 percent. (b) Conversation intimacy, in blue: centered near 0.63, 89 percent HDI 0.35 to 0.92, entirely outside the ROPE, pd 99.99 percent. (c) Closeness to partner (IOS), in blue: change in expected rating centered near 0.69, 89 percent HDI 0.27 to 1.15, entirely outside the ROPE, pd 99.44 percent.}
\end{figure*}

All three subjective measures improved with the intervention (\autoref{fig:posterior_diffs}), although the effect on closeness was less robust than the others. For each measure, the HDI excluded zero, the pd exceeded 98\%, and less than 1\% of the HDI fell inside the ROPE, so all three effects can be considered existing and practically relevant~\cite{makowski_indices_2019}. Independent of the intervention, participants felt less close to their partner in the second week ($-1.28$ logit, 89\% HDI [$-2.07$, $-0.45$], pd = 99\%), and perceived distraction and intimacy showed a similar but less certain decline (pd = 94\% and 90\%). This decline affected both conditions equally and does not explain the intervention effects. We found no evidence of order effects for any outcome (\autoref{tab:parameters}).

\begin{itemize}[itemsep=4pt, parsep=0pt, topsep=3pt, leftmargin=0pt, label={}]

\item \textbf{Perceived Distraction of Self and Others.}
The intervention yielded lower perceived distraction compared to the control condition ($\Delta = -0.55$, 89\% HDI $[-0.88, -0.21]$). The probability of direction was $pd = 99.5\%$, and 0\% of the HDI fell within the ROPE ($[-0.13, 0.13]$). The model yielded a marginal $R^2$ of 0.13 and a conditional $R^2$ of 0.63. See \autoref{fig:diff_pdso}.

\item \textbf{Perceived Conversation Intimacy.}
The intervention yielded higher perceived conversation intimacy ($\Delta = 0.62$, 89\% HDI [$0.33$, $0.90$]). The probability of direction was $pd > 99.9\%$, and 0\% of the HDI fell within the ROPE ([$-0.12$, $0.12$]). The model yielded a marginal $R^2$ of 0.13 and a conditional $R^2$ of 0.69. See \autoref{fig:diff_pci}.

\item \textbf{Inclusion of Other in the Self.}
The intervention yielded greater perceived closeness to the partner compared to the control condition, with the expected rating $0.59$ points higher (89\% HDI [$0.16$, $1.02$]). The probability of direction was $pd = 98.6\%$ and 0.6\% of the HDI fell within the ROPE ([$-0.18$, $0.18$]). The model yielded a marginal $R^2$ of 0.08 and a conditional $R^2$ of 0.80. See \autoref{fig:diff_ios}. This effect was the least robust of the subjective measures, as it showed prior-data conflicts (\autoref{app:prior_checks}), and became undecided at a ROPE width of 0.12~SD (\autoref{app:rope_sensitivity}). 

\end{itemize}

\subsubsection{Context of Phubbing}\label{sec:context}
\begin{figure}[h!]
\centering
    \begin{subfigure}[t]{0.74\linewidth}
    \centering
    \includegraphics[width=\linewidth]{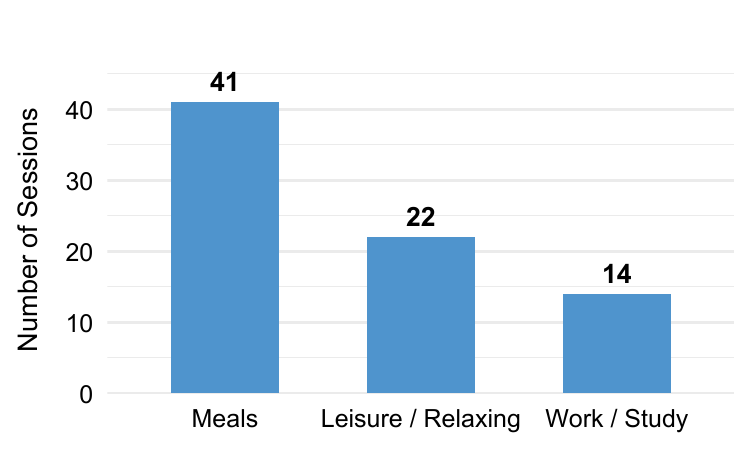}
    \caption{Self-reported context in which phubbing occurred.}
    \label{fig:context_csi}
\end{subfigure}
\hfill
\begin{subfigure}[t]{0.74\linewidth}
    \centering
    \includegraphics[width=\linewidth]{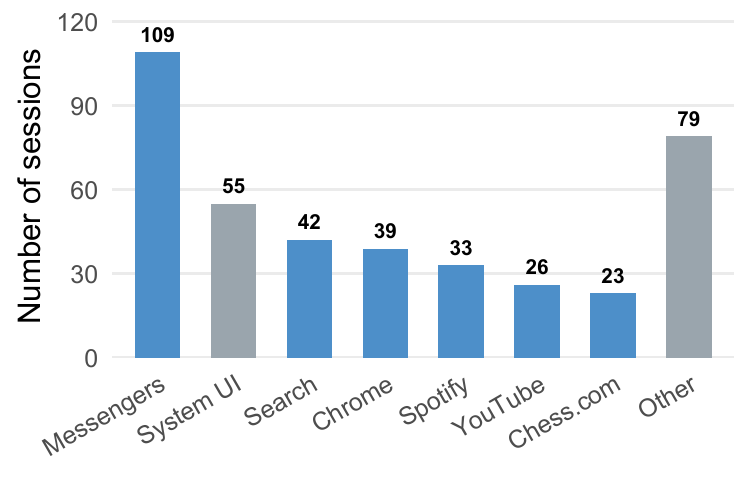}
    \caption{Applications used during social encounters.}
    \label{fig:context_apps}
\end{subfigure}
    \caption{Context of phubbing. (\subref{fig:context_csi}) shows the self-reported situations participants were in when phubbing occurred, and (\subref{fig:context_apps}) shows which applications were used during social encounters. As one phone use session can involve several applications, the counts are non-exclusive and do not sum to the total number of sessions.}
    \Description{Two bar charts of where phubbing occurred and what participants did on their phones. Panel (a) plots the number of sessions from 0 to 40 across three self-reported contexts, with Meals at 41, Leisure or Relaxing at 22, and Work or Study at 14. Panel (b) plots the number of sessions from 0 to 120 across application categories, with Messengers at 109, System UI at 55, Search at 42, Chrome at 39, Spotify at 33, YouTube at 26, Chess.com at 23, and a residual Other bar at 79 shown in a lighter shade.}

    \label{fig:context_phubbing}
\end{figure}

We analyzed the participants' situational context of the social encounter involving phubbing by categorizing free-text responses into three categories: Meals, Leisure/~Relaxing, and Work/~Study (see \autoref{fig:context_csi}). The majority of encounters took place during meals ($n$ = 41, 53.2\%; e.g., \textit{"Breakfast"}, \textit{"Dinner together"}, and \textit{"Cooking"}), followed by leisure or relaxing activities ($n$ = 22, 28.6\%; e.g., \textit{"Chilling,"} \textit{"Game night,"} \textit{"Movie night,"} \textit{"Sitting together"}), and work- or study-related contexts ($n$ = 14, 18.2\%; e.g., \textit{"Working together,"} \textit{"Study meeting,"} \textit{"Learning together"}). A small number of responses described mixed or ambiguous contexts that spanned more than one category (e.g., \textit{"Dinner, chill, work;"} \textit{"Lunch together, working next to each other after;"}). These were assigned to the category that best reflected the primary described activity.

We also examined the applications recorded during phone use within social encounters, captured through Android's accessibility service~\cite{android_accessibility_service}. Application data were available for only 283 of the 669 phone use sessions and 9 of 20 participants, so the following distribution should be read as a partial view rather than a complete account, as it reflects only those sessions the service happened to capture and may over-represent the devices on which it worked reliably. As a session can involve several applications, counts are non-exclusive. We grouped applications by function, with \textit{Messengers} including WhatsApp, Telegram, Signal, and SMS, \textit{Search} comprising web and on-device search, and \textit{System UI} comprising system components such as always-on displays, and excluding keyboard packages. \textit{Messengers} appeared in 109 of the 283 sessions (38.5\%), almost entirely driven by WhatsApp ($n$ = 104), followed by \textit{Search} ($n$ = 42), \textit{Chrome} ($n$ = 39), \textit{Spotify} ($n$ = 33), \textit{YouTube} ($n$ = 26), and \textit{Chess.com} ($n$ = 23). The remaining applications ($n$ = 79) covered email, social media, camera, navigation, and banking (see \autoref{fig:context_apps}).

\section{Discussion}
Phubbing is often perceived as impolite~\cite{Miller-Ott.2017, FORGAYS2014314, avgustis_respecifying_2023, alsaggaf_phubbing_2019}, and harmful to the quality of social encounters~\cite{chotpitayasunondh_effects_2018, vanden_abeele_phubbing_2019}. 
However, prior interventions addressing such behavior have rarely been evaluated in the field~\cite{reiter_investigating_2024}, and the social encounters they target had to be initiated or reported manually~\cite{ko_lock_2016, choi_lockdoll_2016}. Motivated by these gaps, we conducted a two-week counterbalanced within-subject field study with 20 participants in 10 pairs. A custom Android application automatically detected social encounters via BLE proximity sensing and displayed a real-time awareness-based pop-up whenever a participant unlocked their phone during a social encounter. We assessed both phubbing behavior and the subjective experience of the social encounters through in-situ questionnaires. Our intervention improved perceived distraction and conversation intimacy, and participants tended to feel closer to their partner. However, it did not change how often participants picked up their phone, but once they did, they spent less of the social encounter on the phone. 
% In the sections below, we first discuss what this pattern means for how such interventions are designed and evaluated, then offer an account of the mechanisms that may produce it, and lastly raise speculations about how our findings could be exploited and how we can safeguard against that

\subsection{The Double Edge of Awareness-Based Interventions}\label{sec:discussion-doubleedge}
Shortening phone use without preventing the pickup may not remove much of the harm, as using the phone at all, even briefly, has been linked to lower perceived intimacy and attentiveness~\cite{vanden_abeele_phubbing_2019, vanden_abeele_effect_2016}. The intervention may therefore have addressed the less harmful part of phubbing, even though participants experienced their encounters more positively. Such asymmetries between experience and behavior were already reported by \citet{meinhardtcantstop2026}. They argue that ``\textit{[...] effective intervention must not only nudge users to stop scrolling [through social media], but also be framed so that users can look back on the experience as supportive rather than coercive}''~\cite[p. 18]{meinhardtcantstop2026}. As our results show, an intervention like ours can be considered successful or unsuccessful depending on what is measured, which means that designers and researchers should be aware (and perhaps state this from the outset) whether they are designing interventions for subjective well-being and experience or for objective behavior change. This divergence makes awareness-based interventions harder to evaluate, and in the sections below we discuss three potential implications.

\subsubsection{Leaving Agency with the User}
Restrictive interventions that block phones or applications can limit usage, but often at the cost of users' sense of agency~\cite{Okeke.2018, lukoff2022designing}. Group-locking approaches such as Lock n' LoL~\cite{ko_lock_2015, ko_lock_2016} even require users to give up control over their own access, and also block phone use that supports a social encounter, such as showing a photo or looking up information for the group~\cite{weber_always_2020, sakel_understanding_2025}. In contrast, an awareness-based \textit{enlightener} intervention~\cite{genc_designing_2020}, such as ours, makes phone use during social encounters salient and leaves the decision to continue to the user, who can tell whether a particular use disrupts or supports the encounter. Although our study did not compare the two approaches, our results show that leaving the decision with the user can still shorten phone use and improve the experience of the encounter, as participants spent about nine percentage points less of the encounter on their phone once they had picked it up and reported less distraction, more intimacy, and greater closeness. Our system could not tell whether phone use disrupted or supported the encounter, so the pop-up also appeared when participants used it as part of the social encounter, for example, to look up information they were talking about. Because the pop-up only interrupted and did not block, this false trigger cost participants a tap rather than access to their device. Nonetheless, future interventions should distinguish disengagement from shared engagement, since an intervention that triggers on shared use interrupts the very behavior it should protect, in line with calls to support meaningful rather than less phone use~\cite{almoallim_patterns_2023, Terzimehic.2022b}. Our results further suggest that such interventions should act earlier. As our pop-up appeared only after unlocking, it could not affect the pickup it responded to, and pickups in later encounters did not change with the intervention. For example, a distinct vibration when the phone is lifted during a social encounter could address the pickup without blocking access~\cite{Okeke.2018}, provided it differs clearly from notification vibrations and still gives the user agency to choose whether they want to not use their phone or continue using it.

\subsubsection{Awareness as a Potential Precursor to Behavior Change}
The subjective improvements and the shorter phone use may point to a mechanism that precedes broader behavioral change. Behavior-change theories such as the \textit{transtheoretical model of behavior change} position contemplation or awareness as an early step toward changing established behaviors~\cite{prochaska_search_1992}. This is particularly relevant for phubbing, which often occurs without conscious intent~\cite{chotpitayasunondh_how_2016, avgustis_respecifying_2023, martinsson_coworker_2025}. Our intervention was designed to create such awareness~\cite{genc_designing_2020}. The resulting improvements in perceived distraction, conversation intimacy, and closeness, as well as shortened phone usage, suggest that this awareness may have influenced participants' immediate experience, even though it did not reduce how often participants picked up their phone. Because the pop-up does not block access, it was not designed to be removed after the study but could remain in place, creating awareness for each pickup during a social encounter. If awareness is the first step, the shorter phone use we observed may be an early sign of change that may eventually also reduce pickups, but a two-week study may be too short to show. Our data offer a tentative indication in this direction, as participants tended to pick up their phones less in the second week, independent of the intervention (pd = 97\%, \hyperref[sec:percentage]{Section~\ref*{sec:percentage}}). As this decline occurred in both conditions, it more likely reflects awareness raised by taking part in the study itself, for example through the questionnaires. However, a pop-up that appears on every pickup may also become familiar and be dismissed without attention, so whether its effects last remains open. As our system is openly available (see \nameref{sec:opensience}), future work can use it to test this question in deployments over several months and with larger samples.

% However, our data could also be read the opposite way, with awareness replacing behavioral change rather than preceding it, as an intervention that makes phone use feel more acceptable may also remove the discomfort that would otherwise prompt people to stop. A pop-up that appears on every pickup may also become familiar and be dismissed without attention, so whether its effects last remains open.

\subsubsection{The Risk of Wellbeing-washing}
Our results let us speculate on the potential risk of interventions being presented as successful based on experience alone. Participants reported less distraction and more intimacy, and once they had picked up their phone, they spent less of the encounter on it. Yet, the intervention did not change how often they picked up their phone (\hyperref[sec:percentage]{Section~\ref*{sec:percentage}}). Reporting only the subjective outcomes would therefore have overstated what the intervention changed and made it look more successful. We speculate that platforms that earn money from engagement may find such a selective view attractive. A feature that only makes phone use feel better would not stop people from picking up their phones, while a feature that reduces phone use could cost them engagement. Facebook, for example, has framed active engagement such as commenting and messaging as healthy while leaving the value of engagement itself unquestioned~\cite{docherty_facebooks_2020}. \citet{beattie_framing_2020} argue that with its digital wellbeing tools, Facebook uses the same words as its critics without changing its products. The company thus presents itself as the solution to a problem it created. We refer to this potential risk as \textit{wellbeing-washing}, in analogy to greenwashing~\cite{delmas_drivers_2011}. Just as greenwashing makes a product look environmentally friendly without reducing its environmental harm, wellbeing-washing would use wellbeing features to make a product look healthier without changing the design that causes the harm. As our study did not examine how platforms use such features, this risk remains speculative. Still, platforms may have little reason to report whether their wellbeing features actually change behavior. We therefore call on researchers to report both subjective experience and behavior when evaluating interventions.

\subsection{Where Phubbing Happens and What People Aim For}\label{sec:discussion-context}
More than half of the detected phubbing sessions occurred during meals, whereas only 18.2\% occurred in work or study settings. This differs from \citet{alsaggaf_phubbing_2019}, who found mealtimes among the situations in which respondents were least likely to use their phones. The discrepancy likely reflects different denominators. Their survey measures the likelihood of phubbing within a situation, whereas our data capture where detected social encounters actually occurred. For intervention design, this distinction matters as interventions need to be present where the behavior occurs.

Among the nine participants for whom application data were available, messengers dominated, followed by browsing and search, while entertainment was rare (see \hyperref[sec:context]{Section~\ref*{sec:context}}). This pattern suggests that phubbing may not always reflect a desire for digital entertainment. Social anxiety has been associated with increased phubbing behavior~\cite{Sun10092022}, suggesting that difficulty engaging in a social encounter may itself be one reason people turn to their phones. \citet{martinsson_coworker_2025} even report that ``\textit{[...] habitual phone use was especially associated with certain contextual triggers, such as lulls in the conversation [...]}''~\cite[p. 164]{martinsson_coworker_2025}. In this case, simply reminding users to put their phone away addresses the symptom rather than its cause. Rather than only discouraging phone use, systems could support the social encounter that users may be struggling to maintain. For example, SocialMind~\cite{yang_socialmind_2025} and StARe~\cite{rivu_stare_2020} provide users with information to support a live conversation via AR glasses, such as conversational cues and topic generation. Such systems could therefore complement phubbing interventions by giving hints on how to re-engage in social encounters after phubbing was detected. 
Importantly, these findings are descriptive and should be interpreted cautiously, as we did not measure participants' reasons for using their phones. Further, application data were available for only 9 of 20 participants.

\subsection{Why a One-Sided Intervention Changed the Experience}\label{sec:onesidedintervention}
Our intervention appeared only on the phone of the person who had unlocked it. The partner was never informed that an intervention had been shown. Hence, participants who used their phones during a social encounter already knew they had unlocked their phones and that they were with someone. What our intervention added was the coincidence of those two facts. This may be particularly relevant because phone checking during social encounters often occurs habitually and without intent~\cite{chotpitayasunondh_how_2016, avgustis_respecifying_2023, martinsson_coworker_2025}. Such \textit{checking habit} can be brief~\cite{oulasvirta_habits_2012}, as is also evident in our data, approx. 48\% of all phubbing behavior lasted less than one minute (see \autoref{app:descriptive}).

But why would an intervention improve the experience of the social encounter of the person on the phone? Directing attention toward one's own behavior prompts a comparison of that behavior against personal standards~\cite{duval1972theory}, and since most people consider phubbing inappropriate themselves~\cite{Miller-Ott.2017, FORGAYS2014314}, being made aware of it may have produced a sense of guilt toward the partner. Such guilt might motivate people to pay attention to their partners and to repair relationship damage, and the failure to give a partner sufficient attention is among the most common causes of guilt in close relationships~\cite{baumeister_guilt_1994}. Hence, participants who felt \textit{caught} by the intervention may have returned to the social encounter more deliberately and put more effort into it, experiencing it more positively after our intervention occurred. Since we did not measure guilt, however, this explanation remains speculative. Yet, this improvement is one-sided. Our data cannot say whether the partner, who experiences the harm of phubbing~\cite{Miller-Ott.2017, FORGAYS2014314, avgustis_respecifying_2023, alsaggaf_phubbing_2019, roberts_my_2016}, noticed any difference. If participants returned to the social encounter with more attention, the partner may have benefited too. If participants only judged their own behavior more favorably, possibly primed by the intervention itself, the person who caused the harm felt better while the person who experienced it may not have. Both readings produce the same self-reports. An intervention in a shared situation therefore cannot be evaluated through the person receiving it alone, as it may otherwise appear successful without changing anything for the person it is meant to protect.

\subsection{Limitations and Future Work}
This research comes with several limitations. First, a social encounter is detected from BLE proximity and therefore serves as a proxy for a social encounter rather than a measurement of it. Being within 3.6\,m of a partner indicates social distance~\cite{hall1966hidden}, but does not guarantee that participants were attending to each other, and partners in adjacent rooms may also have been detected as co-present. Such cases would add encounters without phone use and may partly explain why only 15.8\% of our encounters involved phone use, compared with 62\% of social encounters observed by \citet{vanden_abeele_phubbing_2019}. However, this difference mainly reflects encounter length, as their study only included social encounters of at least ten minutes~\cite{vanden_abeele_phubbing_2019}. In our study, the share of encounters with phone use accordingly rose from 7.5\% for encounters under five minutes to 45.9\% for those of at least ten minutes.
More direct detection could further reduce misclassified social encounters, as recent work has explored detecting social encounters via smartwatches~\cite{ahmed2026socialpulse, liang_automated_2023, zhang_detecting_2026}. But these detection models are not openly available, which prevented us from incorporating them. Future work should therefore combine proximity sensing with more direct cues, such as motion or speech activity, or validate encounters against self-reports. The many encounters without phone use also explain why the behavioral model accounted for little of the variation in phubbing behavior (marginal $R^2 = 0.01$). Because phone use varied strongly between encounters, this low $R^2$ mainly reflects the many encounters with no phubbing behavior to reduce, rather than a small intervention effect. For the subjective measures, in contrast, most of the variation lay between participants and dyads (conditional $R^2$ between 0.63 and 0.80). This aligns with prior work pointing toward personalized intervention design~\cite{meinhardt_scrolling_2025, meinhardtcantstop2026}.

Second, subjective measures were collected only after social encounters in which participants used their phones. Although the intervention did not change whether participants picked up their phone, it shortened phone use, so the encounters sampled in the two conditions may still have differed, making the subjective comparison partly dependent on which encounters were captured. In addition, the questionnaires already hinted at the study’s focus on phubbing behavior, which may have encouraged socially desirable responses. Because the questionnaires were identical in both conditions, such responding likely affected both, but it may have been stronger after an intervention, especially for dyads who started with the control condition and completed that week before seeing the first pop-up. This may also explain the unexpectedly large shift in closeness (IOS) of 0.59 points, a measure usually used to capture trait closeness~\cite{aron1992inclusion}. The IOS effect was also the least robust of our subjective measures (see \hyperref[sec:subjective]{Section~\ref*{sec:subjective}}), with large differences between dyads and a decline in the second week (\autoref{tab:parameters}). Within individual participants, closeness hardly changed (\autoref{tab:descriptives}); therefore, its direction is more reliable than its size. Nevertheless, triggering the survey immediately after phubbing allowed us to capture participants' experiences in their everyday context, providing a more ecologically valid assessment than prior research~\cite{jensen_provotyping_2023, khatra_agent-based_2024, choi_lockdoll_2016}.

Third, the in-situ questionnaires were answered for only a subset of the encounters that triggered them. Of the 368 social encounters involving phone use, 77 prompts were completed (37 control, 40 intervention), a response rate of 20.9\%. Low compliance is a known property of experience sampling in the field~\cite{verbeij_accuracy_2021}, and it is the price of measuring experience in situ rather than retrospectively. Yet, together with the rather small sample of ten dyads, it limits how far the survey findings generalize. Larger samples would also allow estimating how the intervention effect differs between relationship types. Further, deployments of a month or more (e.g., 13 weeks~\cite{haliburton_longitudinal_2024}) could show whether participants habituate to the pop-up, whether the subjective improvements persist, and whether repeated awareness eventually reduces the pickup itself. 

Finally, our measures capture only the experience of the person who used their phone, although the negative effects of phubbing primarily affect the partner~\cite{Miller-Ott.2017, FORGAYS2014314, avgustis_respecifying_2023, alsaggaf_phubbing_2019, roberts_my_2016}. Although both partners participated in the study, our survey was triggered only on the phone of the person who had just used it, so the proposed guilt mechanism (see \hyperref[sec:onesidedintervention]{Section~\ref*{sec:onesidedintervention}}) and any benefit for the partner remain speculative. Prompting the partner to complete a survey would itself require phone use and could introduce or reinforce the very behavior being studied. Future evaluations should therefore find ways to capture both perspectives without disrupting the encounters, for example through partner-level assessments collected outside the encounter.

\section{Conclusion}
Phone use during social encounters commonly harms the quality of social encounters and is difficult to address because it often occurs without deliberate intent. We investigated whether a real-time awareness-based intervention could mitigate phubbing behavior during everyday social encounters. In a two-week field study with 20 participants in 10 pairs, a custom Android application automatically detected social encounters through BLE proximity sensing and displayed a pop-up whenever participants used their phones during these encounters. Participants reported less distraction and greater conversation intimacy, and tended to feel closer to their partner. However, the intervention did not make participants pick up their phone less often, but once they did, it reduced their usage time. Our findings suggest that the value of an awareness-based intervention during phubbing may lie less in preventing phone use than in changing how people experience their social encounters while retaining control over their devices. Preventing the pickup, which may itself already disrupt a social encounter, would require acting before it. We further argue that phubbing interventions should be evaluated using both behavioral measures and subjective experience, should distinguish whether the phone is picked up from how long it is used during social encounters, and should consider the experiences of all people involved in a social encounter.

\section*{Open Science}\label{sec:opensience}
The application used for this study is openly available at:\\
\url{https://github.com/luca-maxim/close-encounters-phubbing-app}. 
% To protect participant privacy, all study data is shared in anonymized form.

%TC:ignore

\begin{acks}
This research was supported by the German Research Foundation (DFG) through the project "Beyond Screen Time: Context- and Content-tailored Interventions to Social Media Usage to Enhance Digital Well-being" (project number: \href{https://gepris.dfg.de/project/561828495?lang=en}{561828495}).

\end{acks}

\bibliographystyle{ACM-Reference-Format}
\bibliography{sample-base}

% \newpage

\clearpage
\appendix

\section{Question Items used in the User Study}
\label{app:usedquestionaires}

\begin{table}[h]
\caption{Question items used for subjective experience. Items marked (inv.) were reverse-coded.}
\label{tab:question_items}
\footnotesize
\begin{tabular*}{\columnwidth}{@{}r@{\hspace{0.6em}}p{\dimexpr\columnwidth-1.0em\relax}@{}}
\toprule
\addlinespace[4pt]
\multicolumn{2}{@{}l}{\textbf{Perceived Conversation Intimacy}~\cite{vanden_abeele_phubbing_2019, miller2000miller, descutner1991development}} \\
\multicolumn{2}{@{}l}{\textit{7-point Likert scale, 1 (``strongly disagree'') to 7 (``strongly agree'')}} \\
\addlinespace[4pt]
1 & I felt comfortable enough to share positive and negative experiences with my partner. \\
2 & I sometimes didn't feel comfortable listening to the other person's problems. (inv.) \\
3 & I was able to share my innermost thoughts with the person I was talking to. \\
4 & I confided personal information to the person I was talking to. \\
5 & I had the feeling that the person I was talking to understood my feelings. \\
\addlinespace[4pt]
\midrule
\addlinespace[4pt]
\multicolumn{2}{@{}l}{\textbf{Perceived Distraction of Self and Other}~\cite{vanden_abeele_phubbing_2019, harms2004internal}} \\
\multicolumn{2}{@{}l}{\textit{7-point Likert scale, 1 (``strongly disagree'') to 7 (``strongly agree'')}} \\
\addlinespace[4pt]
1 & I was easily distracted from my conversation partner during our conversations. \\
2 & I remained focused on my partner throughout our interactions. (inv.) \\
3 & During our conversations, my partner did not receive my full attention. \\
4 & My conversation partner remained focused on me throughout our interactions. \\
5 & During our conversations, my partner was easily distracted by me. (inv.) \\
6 & I did not receive my partner's full attention during our conversations. \\
\addlinespace[4pt]
\midrule
\addlinespace[4pt]
\multicolumn{2}{@{}l}{\textbf{Inclusion of Other in the Self}~\cite{aron1992inclusion}} \\
\multicolumn{2}{@{}l}{\textit{7-point pictorial scale, 1 (no overlap) to 7 (almost complete overlap)}} \\
\addlinespace[4pt]
 & Please circle the picture below that best describes your relationship to your study partner. \\
\addlinespace[3pt]
 & \includegraphics{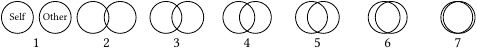} \\
\addlinespace[2pt]
\bottomrule
\end{tabular*}
\end{table}

% \newpage

\section{Descriptive Data of the User Study}\label{app:descriptive}

\begin{table}[h]
\caption{Descriptive statistics for social encounters, phubbing behavior, and subjective measures, including within-person differences.}
\label{tab:descriptives}
\footnotesize
\setlength{\tabcolsep}{3pt}
\begin{tabular*}{\columnwidth}{@{\extracolsep{\fill}}lrrrr@{}}
\toprule
 & \multicolumn{2}{c}{\textbf{Control}} & \multicolumn{2}{c}{\textbf{Intervention}} \\
\cmidrule(lr){2-3}\cmidrule(l){4-5}
\textbf{Social encounters} & \multicolumn{2}{c}{} & \multicolumn{2}{c}{} \\
Total social encounters & \multicolumn{2}{c}{1{,}258} & \multicolumn{2}{c}{1{,}071} \\
\quad \textit{Without phone use} & \multicolumn{2}{c}{\textit{1{,}049 (83.4\%)}} & \multicolumn{2}{c}{\textit{912 (85.2\%)}} \\
\quad \textit{With phone use} & \multicolumn{2}{c}{\textit{209 (16.6\%)}} & \multicolumn{2}{c}{\textit{159 (14.8\%)}} \\
\midrule
\textbf{Phubbing behavior} & $M$ ($SD$) & $Mdn$ & $M$ ($SD$) & $Mdn$ \\
\multicolumn{5}{@{}l}{\textit{All social encounters}} \\
\quad \% of social encounters spent phubbing & 4.65 (14.9) & 0.00 & 3.43 (13.2) & 0.00 \\
\multicolumn{5}{@{}l}{\textit{Social encounters with phone use only}} \\
\quad Phubbing duration (min) & 4.5 (6.3) & 1.8 & 1.9 (3.2) & 0.6 \\
\quad \% of social encounters spent phubbing & 28.0 (26.3) & 18.3 & 23.1 (26.9) & 11.2 \\
\midrule
\textbf{Subjective measures} (scale 1--7) & $M$ ($SD$) & $Mdn$ & $M$ ($SD$) & $Mdn$ \\
Perceived Distraction of Self and Other & 3.18 (1.15) & 3.33 & 2.30 (1.22) & 2.00 \\
Perceived Conversation Intimacy & 5.26 (0.99) & 5.60 & 5.66 (1.26) & 6.10 \\
Inclusion of Other in the Self & 4.70 (1.71) & 5.00 & 4.90 (1.88) & 6.00 \\
Responses ($n$) & \multicolumn{2}{c}{37} & \multicolumn{2}{c}{40} \\
\midrule
\textbf{Within-person difference} & & & $M$ ($SD$) & $Mdn$ \\
\multicolumn{5}{@{}l}{\textit{Intervention minus control}} \\
Perceived Distraction of Self and Other & & & $-0.24$ (0.51) & $-0.24$ \\
Perceived Conversation Intimacy & & & 0.24 (0.84) & 0.65 \\
Inclusion of Other in the Self & & & 0.20 (0.86) & 0.00 \\
\bottomrule
\end{tabular*}
\end{table}

\newpage

\section{Model Specifications and Estimates}
\label{app:parameters}

All models were fitted in \texttt{brms}~\cite{burkner_brms_2015} with condition (intervention vs.\ control), period (week 1 vs.\ 2), and order (intervention first vs.\ control first) as predictors and random intercepts for participants nested within dyads:
\begin{itemize}[leftmargin=1em]
  \item \textbf{Phubbing} (zero-inflated Beta): \texttt{share $\sim$ condition + period + order + (1 | dyad/participant)}, \texttt{zi $\sim$ condition + period + order + (1 | dyad/participant)}, \texttt{$\phi$ $\sim$ condition + period + order}.
  \item \textbf{PDSO, PCI} (Student-$t$): \texttt{rating $\sim$ condition + period + order + (1 | dyad/participant)}
  \item \textbf{IOS} (cumulative logit): \texttt{rating $\sim$ condition + period + order + (1 | dyad/participant)}
\end{itemize}
Fixed effects used weakly informative $\mathcal{N}(0, 1)$ priors~\cite{lemoine_moving_2019}, all other parameters used the \texttt{brms} defaults. Each model ran 4 chains of 11{,}000 iterations (1{,}000 warmup, \texttt{adapt\_delta} = 0.99) and converged ($\hat{R} \leq 1.01$, bulk ESS $> 7{,}000$, no divergent transitions). \autoref{tab:parameters} lists all estimates.

\begin{table}[h]
  \centering
     \caption{Parameter estimates (posterior median [89\% HDI]) and pd for condition, period and order effects. Phubbing: $\mu$ and zi on the logit scale, $\phi$ on the log scale; zi is the probability of no phone use. PDSO and PCI: scale points. IOS: logit scale}
      \label{tab:parameters}
  \footnotesize
    \begin{tabular*}{\columnwidth}{@{\extracolsep{\fill}}llrr@{}}
    \toprule
    Model & Parameter & Estimate [89\% HDI] & pd (\%) \\
    \midrule
    Phubbing & Intercept ($\mu$)       & $-0.51$ [$-0.90$, $-0.09$] & -- \\
             & Condition ($\mu$)       & $-0.41$ [$-0.65$, $-0.18$] & 99.8 \\
             & Period ($\mu$)          & $0.18$ [$-0.06$, $0.41$]   & 89 \\
             & Order ($\mu$)           & $0.18$ [$-0.52$, $0.87$]   & 67 \\
             & Intercept (zi)          & $1.80$ [$1.31$, $2.27$]    & -- \\
             & Condition (zi)          & $-0.05$ [$-0.28$, $0.19$]  & 62.7 \\
             & Period (zi)             & $0.27$ [$0.03$, $0.50$]    & 97 \\
             & Order (zi)              & $-0.10$ [$-0.87$, $0.70$]  & 59 \\
             & Intercept ($\phi$)      & $0.89$ [$0.73$, $1.05$]    & -- \\
             & Condition ($\phi$)      & $0.15$ [$-0.12$, $0.40$]   & 82 \\
             & Period ($\phi$)         & $0.07$ [$-0.19$, $0.32$]   & 66 \\
             & Order ($\phi$)          & $0.12$ [$-0.14$, $0.38$]   & 77 \\
             & SD dyad ($\mu$)         & $0.62$ [$0.28$, $1.04$]    & -- \\
             & SD participant ($\mu$)  & $0.27$ [$0.00$, $0.52$]    & -- \\
             & SD dyad (zi)            & $0.66$ [$0.11$, $1.18$]    & -- \\
             & SD participant (zi)     & $0.61$ [$0.33$, $0.94$]    & -- \\
    \midrule
    PDSO     & Intercept               & $3.40$ [$2.80$, $3.99$]    & -- \\
             & Condition               & $-0.55$ [$-0.88$, $-0.21$] & 99.5 \\
             & Period                  & $0.33$ [$-0.01$, $0.66$]   & 94 \\
             & Order                   & $-0.08$ [$-0.98$, $0.86$]  & 56 \\
             & SD dyad                 & $0.85$ [$0.28$, $1.50$]    & -- \\
             & SD participant          & $0.33$ [$0.00$, $0.78$]    & -- \\
             & $\sigma$                & $0.74$ [$0.61$, $0.87$]    & -- \\
    
    \midrule
    PCI      & Intercept               & $4.94$ [$4.26$, $5.62$]    & -- \\
             & Condition               & $0.62$ [$0.33$, $0.90$]    & $>$99.9 \\
             & Period                  & $-0.23$ [$-0.52$, $0.06$]  & 90 \\
             & Order                   & $-0.64$ [$-1.61$, $0.42$]  & 84 \\
             & SD dyad                 & $0.75$ [$0.00$, $1.38$]    & -- \\
             & SD participant          & $1.00$ [$0.53$, $1.53$]    & -- \\
             & $\sigma$                & $0.59$ [$0.46$, $0.72$]    & -- \\
    \midrule
    IOS      & Threshold $2|3$         & $-3.19$ [$-5.13$, $-1.32$] & -- \\
             & Threshold $3|4$         & $-0.98$ [$-2.74$, $0.80$]  & -- \\
             & Threshold $4|5$         & $0.52$ [$-1.19$, $2.24$]   & -- \\
             & Threshold $5|6$         & $2.03$ [$0.28$, $3.84$]    & -- \\
             & Threshold $6|7$         & $4.68$ [$2.71$, $6.59$]    & -- \\
             & Condition               & $1.08$ [$0.29$, $1.86$]    & 98.6 \\
             & Period                  & $-1.28$ [$-2.07$, $-0.45$] & 99 \\
             & Order                   & $-0.61$ [$-2.09$, $0.98$]  & 74 \\
             & SD dyad                 & $3.59$ [$1.28$, $6.13$]    & -- \\
             & SD participant          & $2.10$ [$0.41$, $4.12$]    & -- \\
    
    \bottomrule
  \end{tabular*}
\end{table}

\newpage

\section{Prior Sensitivity}\label{app:prior_checks}
We assessed prior sensitivity with power-scaling sensitivity analysis (\texttt{priorsense} package)~\cite{kallioinen_detecting_2024}, which measures how much the posterior changes when the prior or the data (likelihood) are slightly strengthened or weakened. We used the default threshold of 0.05 to indicate sensitivity. When only the likelihood is sensitive, the estimate is dominated by the data. When both are sensitive, prior and data pull in different directions (prior-data conflict). When only the prior is sensitive, the data carry little information on that parameter. All condition and period effects for phubbing behavior, PDSO, and PCI were dominated by the data (\autoref{tab:prior_sensitivity}). For IOS, the condition and period effects showed prior-data conflict. We therefore refitted the IOS model with a wider prior ($\mathcal{N}(0, 2.5)$)~\cite{gelman_weakly_2008}. The effect on the expected rating increased from 0.59 [0.16, 1.02] to 0.73 [0.25, 1.22], with pd = 99\% in both models, and the conflict weakened. The narrower prior therefore did not inflate the IOS effect. Order effects were either insensitive or dominated by the prior, since order varied only between dyads and the data carry little information on it.

\begin{table}[h]
\centering
\caption{Prior sensitivity for all effects. Values $\geq 0.05$ indicate sensitivity. The diagnosis describes whether an estimate depends on the prior or the data.}
\label{tab:prior_sensitivity}
\footnotesize
\begin{tabular*}{\columnwidth}{@{\extracolsep{\fill}}llrrl@{}}
\toprule
Model & Parameter & Prior & Likelihood & Diagnosis \\
\midrule
Phubbing ($\mu$) & Condition & 0.013 & 0.104 & Data-dominated \\
                 & Period    & 0.005 & 0.100 & Data-dominated \\
                 & Order     & 0.024 & 0.015 & Not sensitive \\
Phubbing (zi)    & Condition & 0.003 & 0.080 & Data-dominated \\
                 & Period    & 0.008 & 0.086 & Data-dominated \\
                 & Order     & 0.028 & 0.013 & Not sensitive \\
\midrule
PDSO & Condition & 0.022 & 0.085 & Data-dominated \\
     & Period    & 0.012 & 0.094 & Data-dominated \\
     & Order     & 0.030 & 0.015 & Not sensitive \\
\midrule
PCI  & Condition & 0.026 & 0.115 & Data-dominated \\
     & Period    & 0.011 & 0.119 & Data-dominated \\
     & Order     & 0.073 & 0.016 & Prior-dominated \\
\midrule
IOS  & Condition & 0.123 & 0.141 & Prior-data conflict \\
     & Period    & 0.129 & 0.169 & Prior-data conflict \\
     & Order     & 0.114 & 0.008 & Prior-dominated \\
\midrule
\textit{IOS, $\mathcal{N}(0, 2.5)$} & \textit{Condition} & \textit{0.078} & \textit{0.117} & \textit{Prior-data conflict} \\
\bottomrule
\end{tabular*}
\end{table}

\section{Posterior Predictive Checks}\label{app:posterior_checks}

\begin{figure}[h]
  \centering
  \includegraphics[width=\linewidth]{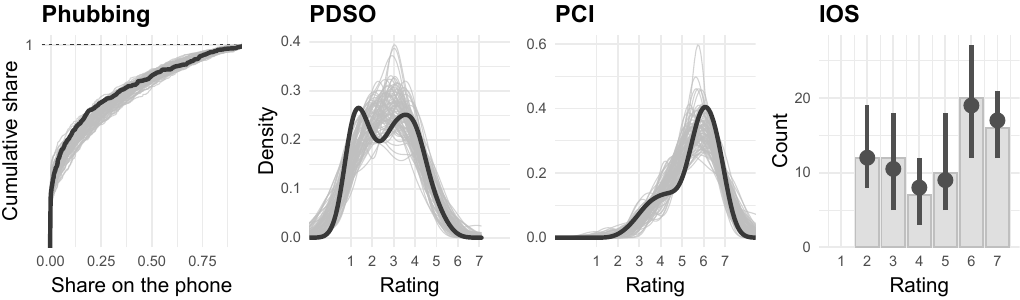}
  \caption{Posterior predictive checks. Dark lines and bars show the observed data, light lines and intervals show 80 draws from the posterior predictive distribution.}
  \Description{Four panels comparing observed data with model simulations. Phubbing behavior: the observed cumulative distribution lies within the simulated curves. PDSO: the observed density has two peaks around 1.5 and 3.5, while simulations show a single peak in between. PCI: observed and simulated densities both peak around 6, with an observed shoulder around 4. IOS: observed counts for ratings 2 to 7 all fall within the predicted intervals.}
  \label{fig:ppc}
\end{figure}

We used posterior predictive checks, which compare the observed data with data simulated from each fitted model. Overall, the models fitted the data well (\autoref{fig:ppc}). For phubbing behavior, the observed distribution lay within the simulated distributions across the whole range, including the share of encounters without phone use. For PDSO, the model reproduced the location and spread of the ratings but not their two peaks, which likely reflect differences between participants. For PCI, the model captured the main peak but only partly the lower ratings around 4. For both, a small share of simulated values fell outside the 1--7 scale, as the Student-$t$ distribution is unbounded. For IOS, all observed category counts fell within the predicted intervals.

\section{ROPE Sensitivity Analysis}\label{app:rope_sensitivity}
\begin{figure}[h!]
  \centering
  \includegraphics[width=\linewidth]{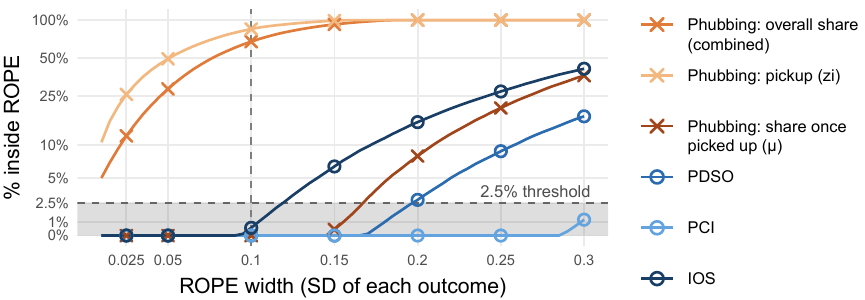}
  \caption{Share of the 89\% HDI inside the ROPE for ROPE widths between 0.01 and 0.3~SD of each outcome. Crosses mark phubbing behavior, circles the subjective measures. Effects below the dashed 2.5\% line count as practically relevant. The vertical dashed line marks the default width of 0.1~SD~\cite{kruschke_rejecting_2018} used in the main analysis.}
  \Description{Line chart with ROPE width from 0.01 to 0.3 standard deviations on the horizontal axis and the share of the 89 percent HDI inside the ROPE, on a stretched scale from 0 to 100 percent, on the vertical axis. A shaded band and a dashed line mark the 2.5 percent threshold, and a vertical dashed line marks the default width of 0.1. Phubbing lines are orange with crosses, subjective lines are blue with circles. The overall share and the pickup effect start around 5 to 10 percent at the narrowest width, are far above the threshold at 0.1 with about 68 and 85 percent, and reach 100 percent from about 0.18 onward. The share once picked up stays at 0 percent until about 0.15 and rises to about 37 percent at 0.3. Closeness rises from 0 percent above about 0.1 to about 41 percent at 0.3, perceived distraction from about 0.17 to about 17 percent, and conversation intimacy stays near 0 percent until about 0.28 and reaches about 1 percent at 0.3.}
  \label{fig:rope_sensitivity}
\end{figure}

We repeated the ROPE analysis for widths between 0.01 and 0.3~SD (\autoref{fig:rope_sensitivity}). The overall share of social encounter time on the phone and the probability of picking up the phone remained undecided at every width, so this result does not stem from a wide behavioral ROPE. All effects reported as practically relevant remained so beyond the default width of 0.1~SD. They became undecided at 0.12~SD (IOS), 0.17~SD (share once picked up), and 0.2~SD (PDSO), while conversation intimacy remained practically relevant up to 0.3~SD.

%TC:endignore

\end{document}